# Computational Representation of Individual Judgment

## An Empirical Study of Explicit Preference Teaching

Marcelo Pham
marcelo@opensim.io

## Abstract

Can a large language model (LLM)-based computational representation carry enough intentionally supplied information about a particular individual to exercise a measurable component of that individual’s judgment? We investigate this question in a bounded food-preference domain using participant-specific representations constructed from explicitly supplied preferences, constraints, and subsequent corrections. Across 99 adult participants and 4,460 participant-item judgments, the representations exhibited a mean participant-level graded agreement of 74.20% with subsequent participant judgments, together with positive ordinal association and heterogeneity across individuals. Correspondence was also observed for items absent from participants’ final explicit profiles, although the adaptive teaching procedure limits interpretation as conventional zero-shot generalization. Compared with a specified indirect-attribute baseline using demographic information and food-novelty orientation, the explicitly taught representations showed 5.24 percentage points higher mean graded agreement, with the comparative difference concentrated primarily in negative participant judgments. Simple constant-rating baselines, systematic differences in use of the rating scale, adaptive in-session teaching, and substantial individual variation constrain stronger claims. The results provide initial evidence that intentionally supplied preference information can support a computational representation exhibiting measurable correspondence with an individual’s subsequent judgments within a specific domain.

## 1. Introduction — The Individual Representation Problem

As large language models (LLMs) become increasingly capable of reasoning and acting, a distinct question arises: what would be required for such a model to exercise judgment not merely competently, but in a way that corresponds to a particular person?

General capability does not by itself produce person-specific judgment. A model may be highly capable while remaining unable, by default, to reproduce how a particular person evaluates alternatives, weighs preferences, or applies boundaries. A plausible human response is not necessarily the response of the individual being represented.

This distinction motivates the problem examined here: **can aspects of an individual human’s judgment be represented computationally?**

The question is narrower than whether a model can reproduce a person in any comprehensive sense. It does not require claims of consciousness, identity replication, or general behavioral prediction. Instead, it asks whether intentionally supplied information about an individual can be encoded in a computational representation and subsequently exercised in a way that exhibits measurable correspondence with that individual’s own judgments.

Preference judgment provides a tractable initial setting for investigating this question. Preferences can be intentionally communicated through examples, ratings, comparisons, constraints, and corrections. They can then be exercised on subsequent alternatives and compared directly with judgments supplied independently by the represented individual.

Food preference was selected as the bounded domain for the present experiment because it is familiar and broadly accessible: nearly everyone has food preferences, aversions, and boundaries that can be expressed without specialized knowledge. It also permits many subjective judgments to be elicited within a relatively short period and provides alternatives ranging from strongly familiar to previously unevaluated. These properties make food useful as an initial experimental domain. Food itself is not the endpoint of individual representation, but a tractable setting in which many judgments can be elicited and evaluated quantitatively.

The empirical question is therefore:

> *To what extent can intentionally supplied preference information support a computational representation whose subsequent judgments align with those of the individual being represented?*

We examine this question using participant-specific representations constructed from explicitly supplied food preferences and constraints. The representations were evaluated against subsequent judgments supplied by the participants they represented.

We characterize the degree of individual alignment, its heterogeneity across participants, evidence of generalization beyond explicitly represented items, robustness across alternative analyses, and systematic failure modes. The empirical object of investigation is not a new model architecture or preference-learning algorithm, but the computational representation of individual judgment itself.

The broader research question is not whether a system can generate human-like judgments. It is:

> *What information about an individual must be represented to remain distinguishable as that individual when judgment is exercised computationally?*

The food experiment reported here is a first empirical probe of that question within the present research program.

# 2. Related Work — From Preference Learning to Individual Representation

User-modeling research has represented individuals through combinations of observed behavior, demographic attributes, preference elicitation, interaction histories, demonstrations, and latent user representations. More recently, LLMs have extended these approaches toward personalized agents, conversational preference learning, and persistent user models (Zhang et al., 2025).

Several neighboring research directions are relevant to the present question. One investigates individual simulation: whether an LLM grounded in substantial information about a particular person can reproduce that person's responses across subsequent tasks. Park et al. (2024), for example, construct agents from interviews and self-reports and evaluate them against later responses from the individuals represented.

A second direction focuses more narrowly on individual judgment. Rather than attempting to simulate a person across tasks, this work examines whether models can reproduce evaluator-specific judgments when different individuals evaluate the same or similar material (Garbacea et al., 2026; He et al., 2026).

A third direction concerns preference elicitation and learning: how information about an individual's preferences can be obtained through examples, ratings, comparisons, demonstrations, conversation, or correction and generalized to subsequent alternatives (Zanker & Jessenitschnig, 2009; Martin et al., 2024; Li et al., 2024; Ma et al., 2026).

Finally, persistent user-model research asks whether information learned about an individual can be retained and reused across later interactions or tasks (Liu et al., 2025; Tan et al., 2025; Zhang et al., 2025; Zhang et al., 2026).

This paper differs from conventional personalization primarily in its objective. A recommendation system constructs or uses information about an individual in order to improve what is recommended to that person (Adomavicius & Tuzhilin, 2005). Here, the representation itself is the object of investigation: whether it can carry sufficient person-specific information to exercise a measurable component of that individual's judgment.

The distinction can be expressed simply:

Recommendation: *What should I choose **for** this person?*<br>
Representation: *What would I choose **as** this person?*

The latter representation is not tied to a particular downstream application. It could subsequently be exercised in recommendation, simulation, decision experiments, or other settings. This paper asks whether such a representation can be constructed and evaluated at all, beginning with a bounded component of preference judgment.

This framing also motivates comparison with indirect representations. Demographic attributes, behavioral histories, and other proxy signals can provide information for population modeling or for constructing representations when direct participation by the individual is unavailable. However, when the objective is to represent the judgment of a particular consenting individual, intentionally supplied information is more directly aligned with the representational target. The present experiment treats one such indirect-attribute representation as a comparative baseline rather than as the central object of study.

# 3. Conceptualization and Research Scope

## 3.1 Judgment as Disposition, Context, and Constraints

We conceptualize judgment as emerging from the interaction of three components:

$$\mathbf{J = D \times C \times K}$$

where $\mathbf{D}$ denotes disposition, $\mathbf{C}$ context, and $\mathbf{K}$ constraints.

Disposition refers to relatively stable preference boundaries, tradeoffs, tolerances, and aversions. Context refers to transient conditions under which judgment is exercised, such as time, environment, social setting, or emotional state. Constraints refer to hard or soft situational limits such as availability, budget, dietary restrictions, or other conditions that restrict feasible alternatives.

The decomposition is conceptually related to interactionist formulations such as Lewin's ($B=f(P,E)$), in which behavior is understood as a function of the person and environment, while separating here the representational components of disposition, context, and constraints (Lewin, 1936).

The multiplicative notation is conceptual rather than a claim that these components combine through a literal mathematical product. It emphasizes interaction: the same disposition can generate different judgments when context or constraints change (Lichtenstein & Slovic, 2006).

This framework is a conceptual decomposition guiding the experiment, not something statistically validated by this paper.

## 3.2 Terminology

A **domain** is a bounded setting or class of situations in which judgment is exercised and evaluated, such as food preference, fashion choice, entertainment preference, team selection, or operational decision-making.

**Disposition** denotes the relatively stable configuration of preference boundaries, tradeoffs, tolerances, and aversions being represented. Representation denotes the computational encoding intended to carry sufficient information about that disposition to exercise judgment.

A **disposition dimension** is an aspect of the individual's disposition that may influence judgment within a domain, such as risk tolerance, novelty tolerance, or particular preference boundaries.

A **signal** is an individual piece of evidence about the person, such as a rating, comparison, example, correction, or constraint.

A **trait abstraction** is a higher-level representation synthesized from multiple signals or dimensions.

An **ontology** is a structured schema connecting signals, dimensions, traits, relationships, and boundaries.

**Judgment** denotes the individual's evaluation of an alternative under some context and constraints.

**Rep** refers to the participant-specific LLM-based computational representation exercised in this experiment to generate food judgments from the participant's supplied information.

**Proxy-based inference** refers here to deriving person-specific information from indirect attributes, observations, or behavioral evidence rather than from information intentionally supplied for the purpose of constructing the representation.

### 3.3 Explicit Teaching

Explicit teaching refers here to intentionally supplied information through which the represented individual communicates aspects of their disposition. It can include examples, ratings, comparisons, corrections, boundaries, preferences, aversions, and known constraints.

Explicit teaching does not imply that the computational system performs no inference. The representation must still generalize from supplied information to alternatives that were not explicitly described.

> *Explicit teaching does not eliminate inference; it changes what inference starts from.*

This differs from reconstructing the person exclusively from indirect observations. Behavioral traces can contain useful evidence about disposition. The representational question, however, is whether those historical observations themselves must remain part of the state once their relevant person-specific information has been captured. For a bounded class of judgments, we adopt a working Markovian approximation: conditional on a sufficiently informative representation of disposition, context, and constraints, distant personal history need not necessarily be queried for every subsequent judgment.

This is a modeling assumption, not an empirical result established by the present experiment.

### 3.4 Stable Disposition and Adaptive Representation

Relative stability of disposition does not imply that its computational representation must remain fixed.

A person may retain a relatively stable preference boundary while the computational representation initially encodes that boundary incompletely. Subsequent teaching or correction can therefore update the representation without implying that the underlying person has changed.

This distinction between **change in the represented state** and **improvement in the representation of that state** becomes important in the adaptive experiment described below.

### 3.5 Scope of the Present Experiment

The present study isolates a restricted preference-judgment component of the framework. It does not attempt to model a complete individual, reproduce arbitrary human behavior, or validate the full interaction among disposition, context, and constraints.

Food preference provides the bounded domain in which the representation question is tested. The experiment focuses specifically on preference judgment: whether information intentionally supplied by an individual can be represented computationally and subsequently exercised to produce judgments that correspond with the individual's own. These judgments are evaluated as stated preferences within the experimental setting, rather than as predictions of subsequent consumption or behavior.

## 4. Experimental Method

### 4.1 Experimental Procedure

The experiment consisted of three principal stages: constraint setting, preference teaching, and a food-rating task. Figure 1 summarizes the experimental procedure.

Participants first supplied food-related constraints and preferences, which were used to construct their participant-specific representation. They then entered a Rating Game in which randomly selected food items were presented sequentially for evaluation by both the participant and their Rep.

**Figure 1.** Experimental procedure

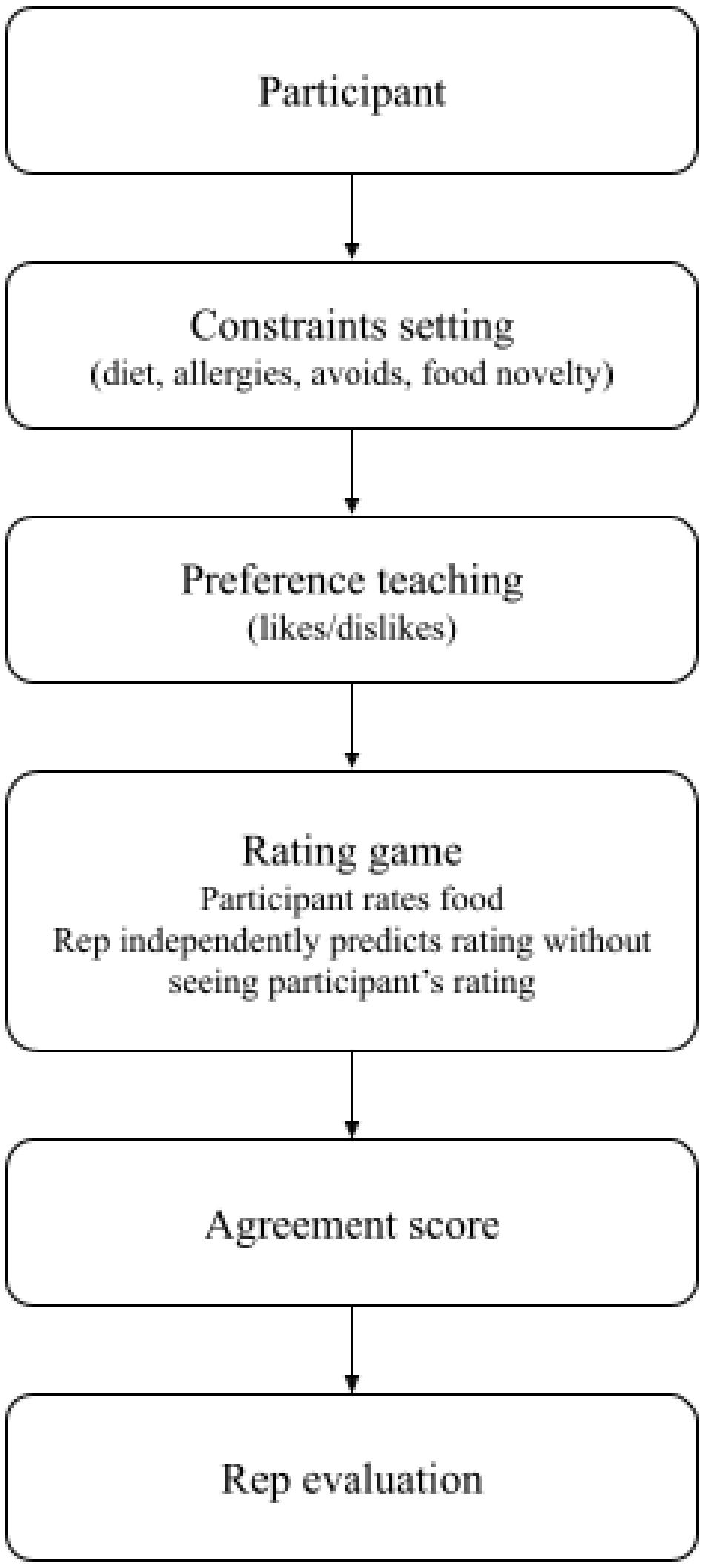

## 4.2 Participants

The original experimental records contained 101 participants. For the present analysis, two participants under 18 were excluded, leaving **99 adult participants and 4,460 participant-item judgments**.

Participants were recruited through the author's personal and professional networks and subsequent referrals. The resulting sample was a non-probability sample and was not intended to represent a defined population. The adult sample was approximately **66.7% male** and included participants from **six countries**.

Participation was self-paced. Participants were encouraged to complete a meaningful set of ratings, but a fixed minimum number of judgments was not enforced as an analytical inclusion criterion. The number of preserved judgments per adult participant ranged from **3 to 282**.

Participants were informed that they were participating in an AI research study and participated voluntarily; some received modest compensation. The study was not conducted under institutional IRB oversight or a formal institutional exemption.

### 4.3 Constraint Setting and Preference Teaching

Participants first supplied dietary pattern; allergies from a seven-item list *(shellfish, nuts, eggs, dairy, soy, gluten, and fish)*; intolerances or foods to avoid from a six-item list *(dairy, gluten, chicken, pork, beef, and spicy food)*; and a mandatory three-level food-novelty orientation (*“I stick to what I know,” “I try new things if they sound good,”* or *“I love trying new things”*). Dietary restrictions, allergies, and intolerances were treated as constraints rather than taste preferences.

Preference teaching then presented a fixed list of 29 foods from which participants explicitly identified likes and dislikes. Participants were required to identify at least four liked and four disliked foods; items not selected as either were not stored as preferences. The exact selected food names, together with the supplied constraints and novelty orientation, formed the participant-specific information used to construct the representation exercised by the Rep.

### 4.4 Rating Game and Adaptive Teaching

Participants evaluated food items randomly selected for each participant from a database of 300 dishes using a five-star ordinal scale. For each participant-item judgment, the participant submitted a rating before the Rep generated its own rating. The Rep did not receive the participant's current-item response. Participants could instead skip an item, in which case no rating pair was created for analysis.

Participants completed the game at their own pace, with no fixed time limit or required minimum or maximum number of ratings.

The rating process also served as an adaptive teaching mechanism. After both ratings were available, the participant's preference profile was automatically updated under two conditions:

- if the participant rated an item **five stars** and the Rep rated it **two stars or lower**, the item was added to the participant's likes;
- if the participant rated an item **one star** and the Rep rated it **four stars or higher**, the item was added to the participant's dislikes.

Subsequent judgments used the updated representation. These corrections updated the computational representation of the participant's expressed preferences; they did not imply a change in the participant's underlying disposition.

### 4.5 Model and Inference Configuration

The Rep used Llama 3.1 8B Instant through the Groq inference service at a temperature of 0.7 (Grattafiori et al., 2024). No participant-specific model fine-tuning was performed. Each participant used the same underlying language model conditioned on that participant's supplied information.

Each inference received the food name as the item input. The participant-specific prompt supplied the participant's exact liked and disliked food names, dietary and safety constraints, and novelty orientation. It instructed the model to use only that profile, treat safety constraints as hard rules rather than taste preferences, reason by clear similarity where appropriate, default conservatively to a rating of 3 when the profile was insufficient, and return a structured rating response.

Each judgment used a fresh inference call. The model did not receive conversational history from previous judgments. Participant-specific profile updates produced through adaptive teaching persisted and were available to subsequent calls.

## 4.6 Proxy-Based Comparative Condition

A proxy-based agent was constructed as the comparative condition. Rather than receiving the participant's intentionally supplied food preferences and constraints, the proxy-based agent received gender, age bracket, ethnicity, and location where supplied, together with the participant's mandatory three-level food-novelty (risk aversion) orientation.

The Rep and proxy-based agent used the same underlying LLM, temperature, food-item input, and five-star rating task. They differed in the participant-specific information supplied to the model.

The proxy-based agent constitutes a **specified indirect-attribute baseline and one form of proxy-based inference**. The comparison therefore evaluates explicit teaching against this particular proxy-based representation under the experimental conditions; it is not intended as a test of proxy-based inference in general.

**Table 1.** Participant-specific information supplied to the Rep and proxy-based comparative condition. A check mark indicates that the information was supplied to that condition; a dash indicates that it was not.

| Information | Rep | Proxy-based agent |
| --- | --- | --- |
| Dietary constraints | ✓ | — |
| Food likes/dislikes | ✓ | — |
| Food-novelty orientation* | ✓ | ✓ |
| Adaptive corrections | ✓ | — |
| Gender / age bracket / ethnicity / location | — | ✓ |
| Underlying LLM / rating task | ✓ | ✓ |

** The same mandatory three-level food-novelty response was supplied to the proxy prompt under the label 'risk aversion (when it comes to foods).'*

## 4.7 Outcome Measures and Statistical Analysis

The primary outcome was correspondence between participants' judgments and the judgments generated by their Reps. **Graded agreement** was calculated from absolute rating distance: exact matches received a score of **1.00**, one-star differences **0.75**, two-star differences **0.50**, and differences of three or more stars **0**.

Because graded agreement awards partial credit and is sensitive to the marginal rating distribution, it is not interpreted as classification accuracy. Complementary measures included **exact-match rate, within-one-star agreement, mean absolute error (MAE), root mean squared error (RMSE), weighted Cohen's kappa, and Spearman rank association**. Simple constant-rating predictors were also evaluated as marginal sanity baselines.

The **participant was treated as the primary inferential unit**. Judgment-level measures were first calculated within each participant and then compared across participants where appropriate.

For paired Rep–proxy comparisons, analyses included the mean participant-level difference, 95% confidence interval, paired t-test, paired Cohen's $d_z$, and counts of participants for whom each condition performed better or tied. A Wilcoxon signed-rank analysis was used as a nonparametric sensitivity check.

Pooled weighted-kappa and Spearman statistics were calculated descriptively across complete participant-item observations. Because participants contributed multiple judgments, these pooled measures were not treated as independent-observation inferential statistics.

## 4.8 Generalization and Robustness Analyses

To examine correspondence beyond food examples explicitly retained in the representation, evaluated items were classified retrospectively using a participant-specific rule-based procedure. Each tested item was compared only with the likes and dislikes stored for that participant and assigned to the first applicable category:

- exact teaching overlap, when the normalized food name matched a taught like or dislike;
- direct variant, when the item represented essentially the same dish with a subtype, topping, protein, or minor preparation difference;
- related food family, when the item shared a documented broader culinary family with a taught food; or
- strictly novel, when none of the preceding relationships applied.

Examples of direct variants include burger versus cheeseburger and beef tacos versus chicken tacos; examples of related-family items include sushi roll versus poke bowl, tacos versus burrito, and fried chicken versus chicken tenders.

Because participant profiles could be updated through adaptive teaching, this retrospective classification was applied relative to each participant's final expanded preference profile. Strict novelty therefore means that no exact, direct-variant, or documented related-family relationship existed between the tested item and any food in that final profile. The analysis evaluates generalization by an adaptively taught representation rather than conventional zero-shot generalization from a static initial profile.

Robustness analyses examined whether the principal comparative result changed materially under alternative scoring rules, increasing minimum numbers of participant judgments, different treatments of repeated participant-food combinations, and simple constant-rating predictors.

The adult dataset contained **4,460 observations representing 4,294 unique participant-food pairs**. Repeated combinations were examined through alternative weighting and exclusion procedures rather than assigned a substantive interpretation.

## 5. Overall Individual-Representation Alignment

The primary analysis examined whether participant-specific Reps exhibited measurable correspondence with subsequent preference judgments supplied by the individuals they represented.

Across participants, mean graded agreement between Rep and participant ratings was **74.20%**. Participant-level agreement was heterogeneous, ranging from **50.00% to 90.91%**, with a median of **76.02%** and an interquartile range of approximately **68.36% to 79.64%**.

Graded agreement awards partial credit according to rating distance and therefore should not be interpreted as classification accuracy.

Across pooled participant-item observations, Rep ratings exactly matched participant ratings in 39.27% of cases and were within one star in 75.87%. Mean absolute error was 0.95 stars, and root mean squared error was 1.38 stars. These pooled values differ from the participant-level means reported in comparative tables because participants contributed unequal numbers of judgments.

Ordinal association provided complementary evidence of correspondence. Across pooled observations, linear weighted Cohen’s kappa was **0.315**, quadratic weighted kappa was **0.435**, and Spearman rank association between participant and Rep ratings was **rho = 0.397**. Because participants contributed multiple observations, these pooled statistics are treated descriptively rather than as estimates based on independent item-level cases.

Taken together, these measures provide evidence of correspondence between participant judgments and those generated by their Reps across multiple complementary measures.

**Figure 2.** Distribution of participant-level Rep alignment. Each participant contributes one mean graded-agreement score across their evaluated food judgments (n = 99). The vertical line indicates the participant-level mean. Graded agreement is a distance-based measure and should not be interpreted as classification accuracy.

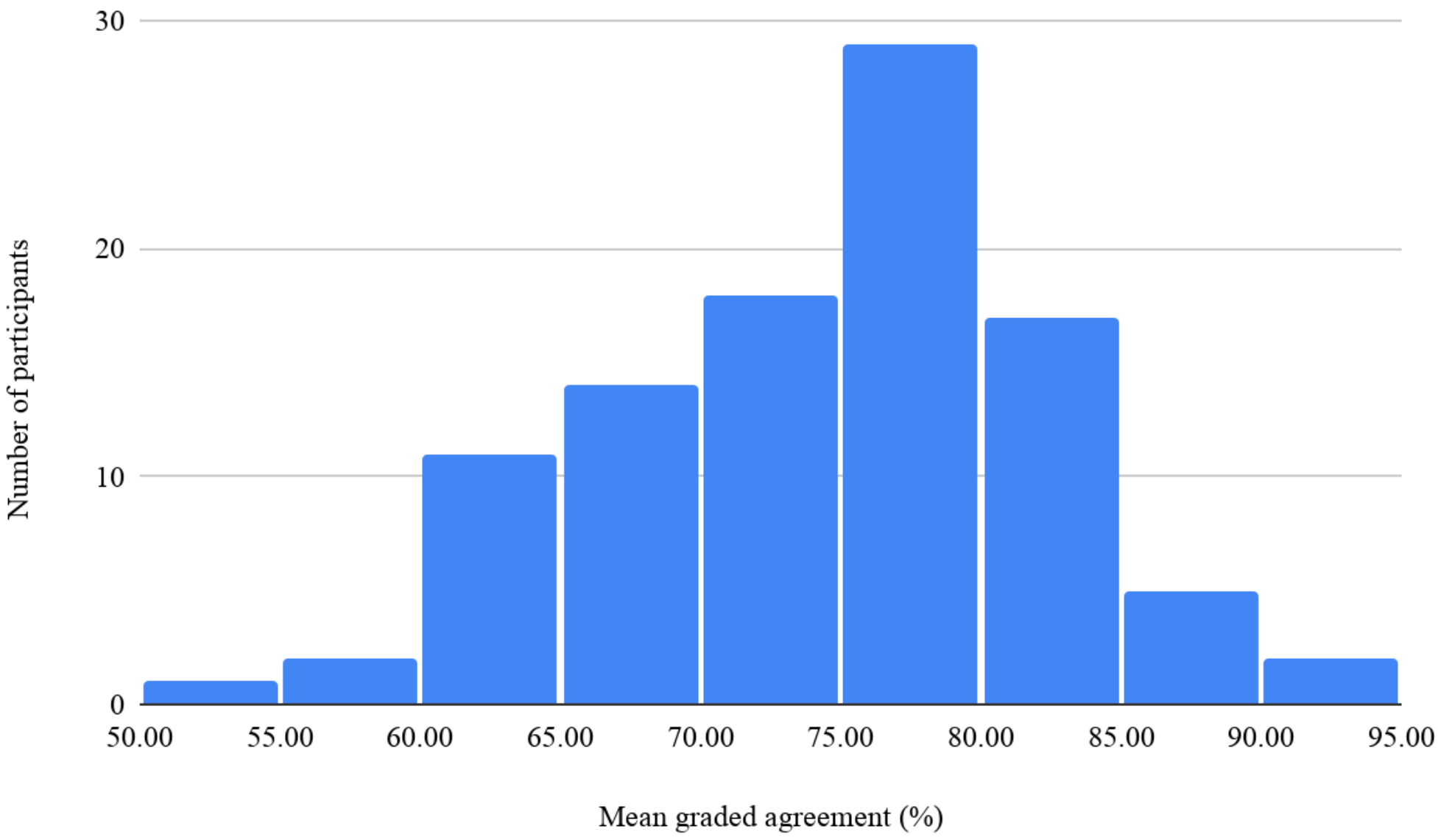

**Table 2.** Participant-level Rep alignment and constant-rating sanity baselines. Values are means across participants (n = 99). Constant predictors return the same rating for every item and contain no participant-specific information. Lower MAE is better.

| Measure | Rep | Always 4 | Always 5 |
| --- | ---: | ---: | ---: |
| Graded agreement (%) | 74.20 | 70.61 | 66.14 |
| Exact match (%) | 37.86 | 24.21 | 39.53 |
| Within one star (%) | 74.57 | 80.65 | 63.74 |
| MAE (stars) | 0.99 | 1.06 | 1.27 |

## 5.1 Marginal Rating Baselines

Participant ratings were positively skewed, with approximately **40.9%** of judgments receiving five stars and **22.9%** receiving four stars. As a result, simple predictors repeatedly producing a favorable rating could obtain relatively high values under proximity-based agreement measures without representing participant-specific variation.

A predictor that always returned four stars obtained mean participant-level graded agreement of **70.61%**, compared with **74.20%** for the Rep. The participant-level difference was approximately **+3.60 percentage points** (95% CI approximately +0.74 to +6.45, $p = .014$).

The complementary measures provide additional perspective on this distinction. An always-five predictor achieved an exact-match rate of approximately **39.53%**, slightly higher than the Rep’s participant-level exact-match rate of **37.86%**. An always-four predictor was within one star of the participant in approximately **80.65%** of judgments, exceeding the Rep’s corresponding participant-level value of **74.57%**.

These sanity baselines illustrate why proximity measures alone are insufficient to establish person-specific correspondence. The Rep's positive ordinal association with participant ratings provides complementary evidence that its judgments varied with those of the individuals represented.

## 6. Generalization Beyond Explicitly Represented Items

To examine whether the Rep could generate judgments beyond exact or closely related food examples retained in its representation, we used the retrospective participant-specific classification described in Section 4.8. We refer to items with no exact, direct-variant, or documented related-family relationship to the participant's final expanded profile as strictly novel.

Of the 4,460 adult participant-item observations, 3,541 (79.4%) were classified as strictly novel. One observation lacked a corresponding proxy rating, leaving 3,540 complete paired observations for comparative analysis.

Within the strictly novel subset, mean participant-level graded agreement between Rep and participant judgments was 77.31%. Participant-level exact-match rate was 38.14%, and mean absolute error was 0.88 stars.

The strictly novel designation was defined relative to the participant's final expanded profile. Because these profiles could include preference examples introduced through adaptive correction during the rating process, a strictly novel item was absent even after such corrections had accumulated.

The observed correspondence therefore was not restricted to exact items explicitly retained in the participant's final profile. However, this is not equivalent to prospective held-out evaluation. A judgment concerning a strictly novel item could have benefited indirectly from earlier corrections involving other foods. The result should therefore be interpreted as generalization by an adaptively taught representation, rather than zero-shot generalization from a static initial teaching set.

The classification also included exact overlaps, direct variants, and related-family items. Those categories are not interpreted as a clean progression of exposure distance because adaptive profile updates prevent reliable reconstruction of whether an item was present before evaluation or added later as a correction.

**Table 3.** Rep alignment on strictly novel food judgments. Values are participant-level means across the 99 adult participants, except observation counts and the share of observations. Strict novelty is defined relative to the final expanded preference profile.

| Measure | Strictly novel subset |
| --- | ---: |
| Participants | 99 |
| Participant-item observations | 3,541 |
| Share of adult observations | 79.4% |
| Mean graded agreement (%) | 77.31 |
| Exact-match rate (%) | 38.14 |
| Mean absolute error (stars) | 0.88 |

# 7. Comparative Indirect-Attribute Baseline

The preceding sections characterize the degree of correspondence between Rep and participant judgments, including on items absent from the final representation. The next question is whether explicit teaching provides an advantage over the proxy-based inference condition represented by the specified indirect-attribute baseline.

Across the 99 participants, mean graded agreement was **74.20% for the Rep and 68.97% for the proxy**, a mean paired difference of **+5.24 percentage points**. The 95% confidence interval was approximately **+2.71 to +7.77 percentage points**, with $t(98) = 4.11$, $p < .001$, and paired Cohen’s $d_z = 0.41$.

The direction of the difference was also observed under alternative measures. Mean participant-level exact-match rates were **37.86% for the Rep and 27.94% for the proxy**, a difference of **+9.92 percentage points**. Mean absolute error was **0.99 stars for the Rep and 1.16 stars for the proxy**, while mean RMSE was **1.38 and 1.49 stars**, respectively.

Across pooled complete observations, linear weighted kappa was **0.315 for the Rep and 0.041 for the proxy**, quadratic weighted kappa was **0.435 and 0.055**, and Spearman rank association was **0.397 and 0.063**, respectively. These pooled ordinal measures are descriptive; participant-level statistics remain the primary basis for inference.

The comparison concerns one specified indirect-attribute representation constructed from demographic characteristics and food-novelty response. It is not information-matched to the Rep and does not constitute a comparison with proxy inference in general.

**Table 4.** Participant-level comparison between the explicitly taught Rep and proxy-based agent. The proxy condition uses the specified indirect-attribute baseline described in Section 4.6. Differences are Rep minus proxy; negative differences for error metrics favor the Rep.

| Measure | Rep | Proxy | Difference |
|---|---:|---:|---:|
| Graded agreement (%) | 74.20 | 68.97 | +5.24 pp |
| Exact-match rate (%) | 37.86 | 27.94 | +9.92 pp |
| Within-one-star agreement (%) | 74.57 | 70.38 | +4.19 pp |
| Mean absolute error (stars) | 0.99 | 1.16 | -0.17 |
| Root mean squared error (stars) | 1.38 | 1.49 | -0.11 |

## 7.1 Where the Comparative Difference Occurred

The Rep–proxy difference varied across participant rating levels.

For foods participants rated **1 or 2 stars**, mean participant-level graded agreement was **56.94% for the Rep and 33.75% for the proxy**, a difference of **+23.18 percentage points** among the 84 participants contributing observations in this range.

For judgments of **3 stars**, mean agreement was **71.85% for the Rep and 72.93% for the proxy**, a difference of **-1.08 percentage points** that was not statistically distinguishable from zero.

For judgments of **4 or 5 stars**, mean agreement was **79.39% for the Rep and 80.17% for the proxy**, a difference of **-0.78 percentage points**, likewise not statistically distinguishable from zero.

The same pattern remained when analysis was restricted to strictly novel items. Among strictly novel foods receiving participant ratings of 1 or 2 stars, mean graded agreement was approximately **63.07% for the Rep and 36.18% for the proxy**, a difference of **+26.89 percentage points**.

At the participant level, the proportion of judgments rated 1 or 2 stars was positively associated with the participant’s Rep-proxy difference (**Spearman rho = 0.386, $p < .001$**). Greater variability in participants’ own ratings was also associated with a larger comparative difference (**rho = 0.422, $p < .001$**).

The pattern suggests that explicitly represented boundaries, aversions, and exceptions may be particularly informative for negative judgments, where the specified indirect-attribute baseline showed substantially weaker correspondence. The present experiment does not isolate which supplied signals account for that difference or establish whether it reflects departure from broader population-level or model-default tendencies.

**Figure 3.** Rep and proxy-based agent alignment conditional on participant judgment. Values are participant-level means within each rating category. The observed Rep–proxy difference is concentrated disproportionately in negative participant judgments.

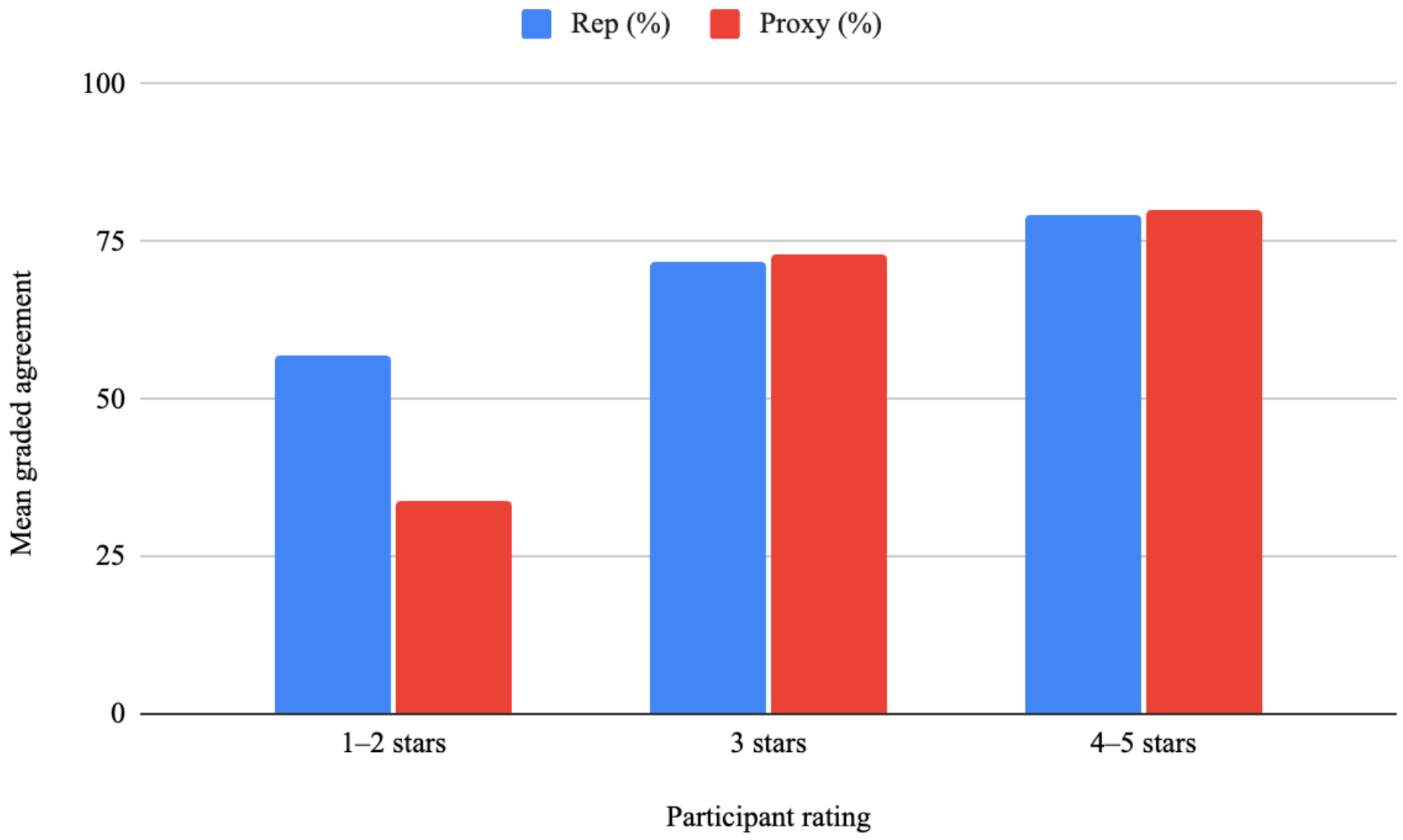

## 7.2 Comparative Heterogeneity Across Individuals

The average comparison also concealed substantial individual variation.

Rep graded agreement exceeded proxy agreement for **73 participants**, while the proxy performed better for **21 participants**, and **5 participants tied**. Participant-level Rep-minus-proxy differences ranged from approximately **-21.4 to +61.7 percentage points**, with a median of **+4.61 percentage points**. The interquartile range extended from approximately **0 to +10.41 percentage points**.

The explicitly taught Rep outperformed the indirect-attribute baseline for most participants, although the magnitude and direction of the difference varied across individuals.

**Figure 4.** Ordered participant-level differences in graded agreement between the Rep and the proxy-based agent. Each bar represents one participant. Positive values favor the Rep; negative values favor the proxy-based agent.

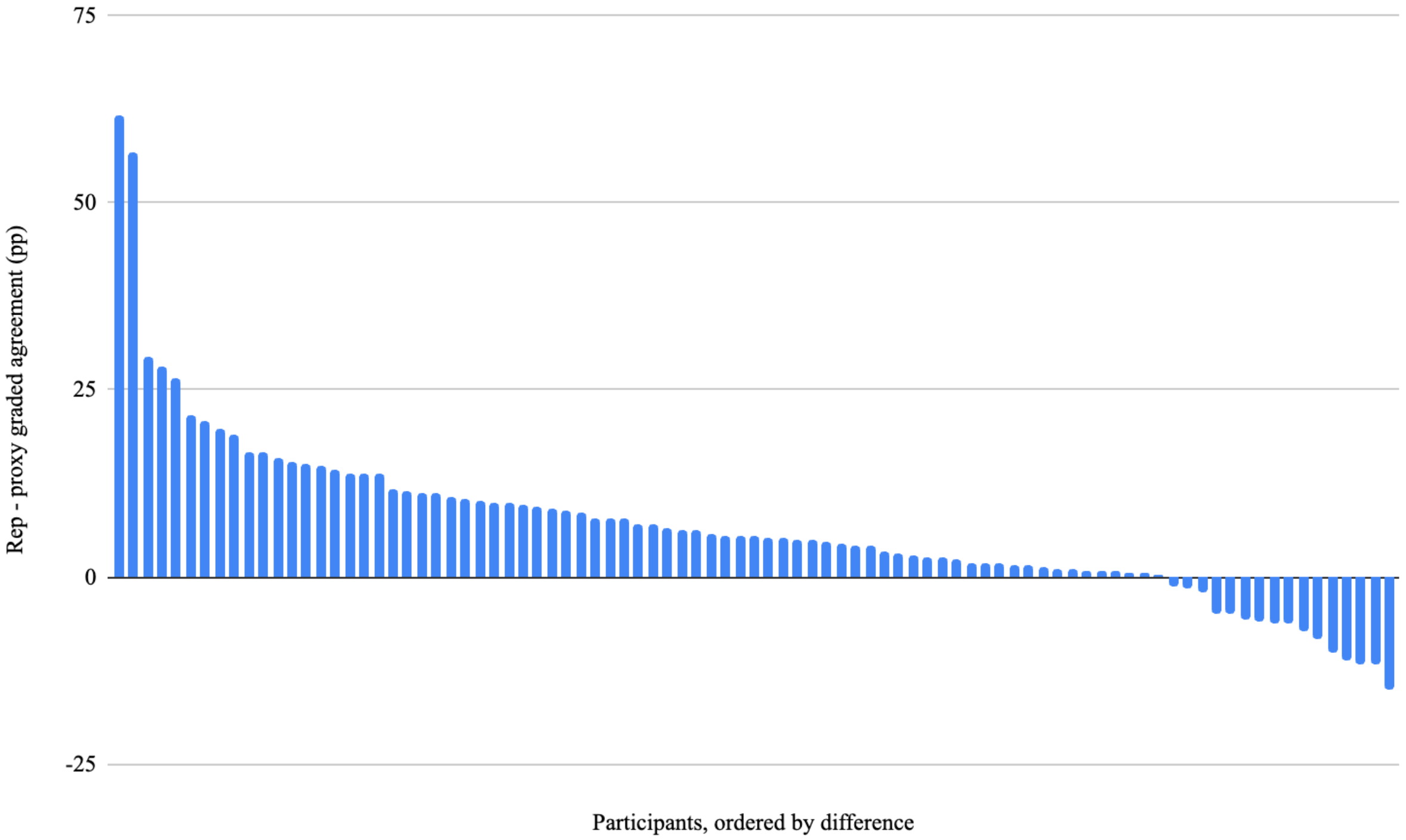

# 8. Robustness and Sensitivity

Sensitivity analyses were conducted to evaluate the robustness of the principal findings to alternative analytical choices.

## 8.1 Alternative Outcome Measures

Under a linear five-level graded rule, exact matches received 1.00, and differences of one, two, three, and four stars received 0.75, 0.50, 0.25, and 0, respectively. Mean participant-level scores were approximately 75.35% for the Rep and 71.07% for the proxy, a difference of +4.27 percentage points.

Under a stricter near-match rule, exact matches received 1.00, one-star differences received 0.50, and differences of two or more stars received 0. Mean participant-level scores were approximately 56.22% for the Rep and 49.16% for the proxy, a difference of +7.05 percentage points.

Exact-match, MAE, RMSE, weighted-kappa, and rank-association analyses likewise yielded the same broad comparative direction, although the magnitude of the difference varied according to the metric.

The comparative result therefore was not specific to the original graded-agreement scoring function.

## 8.2 Sensitivity to Number of Judgments

The number of evaluated items varied substantially among participants. The 99 adults contributed a mean of approximately **45 judgments**, with a median of **30** and a range from **3 to 282**.

Across the full sample, the Rep-proxy graded-agreement difference was **+5.24 percentage points**.

Restricting the sample according to increasing minimum numbers of judgments yielded:

- at least 10 judgments: **+5.59 pp**
- at least 15 judgments: **+6.27 pp**
- at least 20 judgments: **+6.60 pp**
- at least 30 judgments: **+7.00 pp**

The comparative result therefore was not produced by retaining participants with relatively few observations.

### 8.3 Repeated Participant-Food Observations

The 4,460 adult observations represented 4,294 unique participant-food pairs. The remaining 166 observations were evaluations beyond the first occurrence of a participant-food combination, approximately 3.7% of the dataset. Some repeated records were identical, while others contained differing ratings. Because the source of these repetitions could not be established from the preserved data, we evaluated their influence through sensitivity analyses rather than treating them as independent evidence of repeated judgment.

Equal-weighting each unique participant-food pair produced a Rep-proxy difference of approximately **+5.04 percentage points**. Removing repeated participant-food combinations produced a difference of approximately **+4.90 percentage points**, while excluding the three participants responsible for the most extreme repetition produced a difference of approximately **+5.26 percentage points**.

The direction and approximate magnitude of the primary comparative result were therefore not materially dependent on repeated participant-food observations.

## 9. Observed Limits of Representation

The preceding analyses show measurable correspondence between Rep and participant judgments, together with substantial variation across individuals. Two observations help characterize the limits of that correspondence: a systematic difference in use of the rating scale and weaker alignment for some participants. These observations do not establish a common underlying cause, but they identify aspects of representation and evaluation that require further investigation.

### 9.1 Rating-scale distortion

**Table 5.** Distribution of participant and Rep ratings. Percentages represent the share of all 4,460 adult participant-item observations assigned each rating. The table describes marginal rating distributions rather than agreement on individual items.

| Rating | Participant | Rep |
| --- | ---: | ---: |
| 1 star | 10.02% | 11.84% |
| 2 stars | 9.44% | **0.99%** |
| 3 stars | 16.79% | 19.33% |
| 4 stars | 22.85% | 35.31% |
| 5 stars | 40.90% | 32.53% |

Table 5 shows a marked difference in how participants and Reps used the five-point scale. Participants assigned two stars in 9.44% of observations, compared with 0.99% for Reps. Rep ratings were instead more concentrated at three and four stars. This difference matters because a representation may capture broad preference direction while reproducing the individual's judgment scale less faithfully. The present experiment cannot determine whether the pattern arose from the prompt, model, representation, or rating procedure.

## 9.2 Individual variation in alignment

Rep alignment varied substantially across participants. Mean participant-level graded agreement ranged from approximately 50% to 91%, with a median of 76.02% and an interquartile range of 68.36%–79.64%. Thus, the overall mean of 74.20% does not describe every individual's experience equally well.

This variation does not establish why some individuals were represented more closely than others. Differences in preference structure, teaching information, rating behavior, or other factors may contribute, but the present experiment cannot isolate their effects. The observation motivates a further question: how can a representation estimate its own alignment with the particular individual it is intended to represent?

# 10. Discussion

This paper asked whether intentionally supplied preference information could support a computational representation capable of exercising a measurable component of an individual’s judgment. Within a bounded food-preference domain, the answer is cautiously affirmative.

Participant-specific LLM-based representations exhibited nontrivial correspondence with subsequent participant judgments, including positive ordinal association, measurable alignment on items absent from final explicit profiles, and stronger performance than a specified indirect-attribute baseline across several measures. At the same time, correspondence was incomplete, varied substantially across participants, depended materially on the evaluation metric, and exhibited systematic ordinal distortions.

The findings support a bounded but substantive proposition:

> *Intentionally supplied preference information can support a computational representation that exhibits measurable correspondence with an individual's subsequent judgments within a specific domain.*

Food provides the initial experimental setting; whether and how this approach extends to other domains remains an open research question.

## 10.1 From Personalization to Representation

Explicit preference elicitation is common in recommendation and personalization systems (Adomavicius & Tuzhilin, 2005; Zhang et al., 2025). Users routinely supply examples, ratings, likes, dislikes, corrections, and other signals that help a system determine what content or alternatives to present.

The distinction investigated here lies primarily in the objective of the representation.

A recommendation system asks, in effect:

> *What should I choose **for** this person?*

A computational representation asks:

> *What would I choose **as** this person?*

The distinction does not imply that the underlying computational mechanisms must be entirely different. Both may use preference examples, language models, feedback, or learned representations. **The difference is what the system is being optimized to preserve.**

For recommendation, an individual preference may be useful insofar as it improves an external decision or ranking objective. For representation, correspondence with the individual’s own judgment is itself part of the objective.

This shifts the evaluation question. The immediate empirical issue is whether the system carries enough person-specific information for its judgments to track those of the individual being represented. A stronger question—whether outputs are distinguishable as belonging to that individual rather than to other individuals or a generic user—would require direct identity-discrimination or cross-person matching tests and was not evaluated here.

That stronger distinguishability question remains part of the broader representational problem to which the present food experiment provides an initial empirical probe.

## 10.2 Explicit Teaching as a Source of Individual Information

The experiment also supports a distinction between **observing a person** and **being intentionally taught by that person**.

Many computational representations of users are constructed from behavioral histories, demographic attributes, inferred latent preferences, self-reports, demonstrations, or combinations of these sources. Each can provide useful information about an individual.

The present study examines a more deliberate form of input: the person intentionally communicates preferences, aversions, constraints, and examples for the purpose of constructing the representation.

This does not eliminate inference. The model must still generalize from the supplied information to new cases. Instead, explicit teaching changes what that inference begins from.

In the present experiment, the model was not asked to infer an entire food disposition from demographic attributes or historical behavior. It was given information intentionally supplied by the participant and asked to exercise judgment from that representation.

More broadly, explicit teaching provides a computationally approachable mechanism for supplying intentionally communicated, person-specific information to a representation.

That statement remains bounded. The present study does not establish that explicit teaching captures all relevant aspects of individuality, nor that it is always superior to observational or inferred representations. It establishes that intentionally supplied preference information can be represented and exercised computationally with measurable correspondence to subsequent judgments.

## 10.3 Generalization and the Nature of the Representation

The strictly novel analysis provides evidence that the representations were doing more than reproducing exact food examples retained in participant profiles.

Items classified as strictly novel were absent even from the participants’ final expanded profiles, yet Rep judgments continued to exhibit measurable correspondence with participant ratings.

This finding is consistent with generalization from supplied preference information rather than exact-item recall alone.

However, the adaptive nature of the experiment limits stronger interpretation. Because large disagreements could modify the participant’s representation during evaluation, subsequent novel judgments may have benefited indirectly from earlier corrections involving related foods or preference boundaries.

The experiment therefore does not isolate a fixed pre-evaluation representation and ask whether it generalizes zero-shot to a completely untouched test set. Instead, it evaluates something closer to a **persistent adaptive representation**: the person teaches it, the representation exercises judgment, significant disagreements may be corrected, and the updated representation is used again.

If computational representations of individuals are ultimately intended to persist rather than exist only for a single inference, the ability to be corrected by the person being represented may itself be part of the representation process.

The present results therefore characterize an adaptively taught representation. Determining how much alignment is attributable to initial teaching, subsequent correction, or their interaction is a natural next step, requiring prospective comparisons between static and adaptive representations.

## 10.4 The Comparative Difference Was Not Uniform

The comparison with the proxy-based inference condition provides evidence that the information supplied to the model matters. The explicitly taught Reps showed greater average correspondence with participant judgments than the specified proxy-based agent, with the largest differences occurring for negative judgments.

In this food experiment, the Rep-proxy difference was concentrated disproportionately in negative participant judgments. This suggests that explicitly represented boundaries, aversions, and exceptions may be particularly informative for negative judgments, where the specified indirect-attribute baseline showed substantially weaker correspondence. Whether this pattern reflects departures from broader population-level or model-default tendencies remains to be tested directly.

The present design does not separate the contributions of dislikes, dietary or safety constraints, and adaptive corrections. Distinguishing these mechanisms is a useful direction for future experiments, rather than a prerequisite for the observed comparative result.

## 10.5 Representation Quality Is Individual

One of the most important findings is also one of the least compatible with a single headline performance number: representation quality varied substantially across participants.

Some Reps showed particularly high agreement with their corresponding participants' judgments, while others showed more moderate agreement. The comparative advantage also varied across participants: the Rep showed higher graded agreement for 73 participants, the proxy for 21, with 5 ties.

For a study concerned with individual representation, this heterogeneity is not merely statistical noise to be averaged away. It is part of the phenomenon being studied.

A system intended to represent a particular individual cannot be evaluated solely by asking whether average performance across a population is acceptable. It also matters whether the system can determine **how well it currently represents this individual**.

This suggests two related research problems. The first is calibration: estimating how reliably a representation aligns with the particular individual it is intended to represent. The second is causal: determining why some individuals, domains, or judgment structures are easier to represent than others.

The present experiment answers neither question. Its observed variance shows why both deserve direct study.

## 10.6 Representation Is More Than Marginal Similarity

Because participants tended to assign high ratings frequently, trivial constant predictors could achieve surprisingly high graded-agreement, exact-match, or within-one-star scores.

Person-specific correspondence requires more than reproducing the overall distribution of participant ratings; the Rep's judgments should also track differences in the corresponding participant's judgments across items.

This is why ordinal association measures are important in the present study. The Rep exhibited substantially stronger rank and weighted agreement with participant ratings than the indirect baseline despite the skewed marginal distributions.

The present experiment provides evidence of person-specific correspondence through ordinal association with participant judgments and performance beyond simple marginal baselines. At the same time, the strong performance of constant predictors on some proximity measures shows why graded agreement alone is insufficient.

More generally, evaluations of individual representation should distinguish between **marginal resemblance**—producing outputs that resemble what people commonly say—and **person-specific correspondence**—varying in ways that track the represented individual’s own judgments.

A system can appear human-like without being particularly person-specific.

## 10.7 Rating-Scale Fidelity as a Research Direction

The marginal rating distributions reveal a systematic difference in how participants and Reps used the five-star scale, most visibly in the Rep's infrequent use of two-star ratings. This pattern is compatible with the observed overall correspondence, while suggesting that representing preference direction and reproducing rating-scale granularity are distinct challenges.

The present experiment does not isolate the source of this difference. Future work can examine whether more explicit scale definitions, alternative elicitation formats, or improved representation of preference boundaries produce closer correspondence across the full response scale.

The broader implication is that representation quality concerns not only what information is retained about an individual, but also how that information is translated into judgment.

## 10.8 Beyond Food Preferences

Food provides a useful initial domain because preferences can be elicited explicitly, many subsequent participant-Rep judgment pairs can be collected, and correspondence can be measured directly. The broader research objective, however, is not a food-preference model, but the study of computational representations capable of carrying meaningful aspects of an individual's judgment.

Extending this approach will require identifying what information is necessary within other domains, how such information should be elicited and represented, and which components of disposition can support judgment across a broader range of situations. This leads to a larger question:

> *What information about an individual must be represented to remain distinguishable as that individual in computational judgment?*

# 11. Limitations

The present study provides evidence that intentionally supplied information can support a computational representation of a measurable component of individual judgment. Its interpretation is bounded by the experimental domain, the teaching and evaluation procedures, and the comparative condition used.

## 11.1 Scope of the Represented Judgment

The experiment examined stated food-preference judgments. Food was selected as an accessible domain in which participants could communicate preferences and evaluate many alternatives without specialized knowledge. The findings therefore concern correspondence between participant and Rep ratings within this setting. They do not establish correspondence with actual consumption, purchasing behavior, or judgments in other domains.

The broader framework distinguishes disposition, context, and constraints, but the present experiment did not independently manipulate these components. It therefore does not validate the full framework or establish how well a representation would respond to changing circumstances. Extending the approach to other judgment dimensions and testing the effects of context and constraints remain separate empirical questions.

## 11.2 Adaptive Teaching and Representation State

The teaching process was adaptive. Under the specified extreme-disagreement conditions, food items were automatically added to the participant's likes or dislikes, and subsequent judgments used the updated profile. The resulting measurements therefore characterize representations that could incorporate corrections during the experiment.

Complete historical snapshots of every intermediate representation state were not preserved. Consequently, the present data do not permit a clean separation of the contribution of initial teaching from that of subsequent correction. The strictly novel analysis is likewise defined relative to the final expanded profile, rather than a prospectively frozen initial profile. It supports correspondence beyond exact or documented related items retained in that final representation, while leaving the contribution of earlier adaptive updates unresolved.

Participants also contributed widely different numbers of judgments. In an adaptive design, this is not only a measurement-density issue: participants who completed more ratings also had more opportunities for qualifying corrections to update their representations. The observed sensitivity to judgment count may therefore reflect more precise measurement, greater adaptive-teaching exposure, participant self-selection, or some combination of these factors. Prospective experiments comparing static and adaptive representations, with versioned profiles and held-out judgments, would allow these contributions to be examined directly.

## 11.3 Comparative Baseline

The indirect-attribute condition provides a useful comparative baseline representing one specified form of proxy-based inference. It used demographic information and the participant's mandatory three-level food-novelty response, whereas the Rep received intentionally supplied food preferences and constraints. The conditions were therefore not information-matched.

The observed comparative advantage should be interpreted as an advantage over this particular baseline under the present experimental conditions. It does not establish superiority over all proxy-based approaches, behavioral-history models, or alternative preference-learning methods. More closely matched comparisons would help determine which forms of person-specific information contribute most to subsequent judgment correspondence.

## 11.4 Sample and Measurement

The analysis included 99 adult participants recruited through a nonprobability process. Participants contributed unequal numbers of judgments, and the sample was not designed to represent a broader population. The findings therefore characterize the individuals and observations included in this experiment rather than population-level prevalence or performance.

The five-point rating scale also introduced measurement limitations. As shown in Section 9, participants and Reps used the scale differently, particularly in the frequency of two-star ratings. In addition, the positive skew of participant ratings allowed simple constant predictors to achieve relatively high scores on some proximity measures. For this reason, the study reports complementary measures of agreement, error, and ordinal association rather than treating graded agreement alone as evidence of person-specific correspondence.

The dataset also contained repeated participant–food combinations, some with differing ratings. Their influence was examined through sensitivity analyses, but the preserved data do not establish their source. These measurement considerations motivate further work on rating-scale calibration, alternative elicitation formats, and more controlled evaluation procedures.

## 11.5 Interpretation

Taken together, these boundaries define the scope of the present evidence. The study demonstrates measurable correspondence in an adaptively taught, food-domain representation and a comparative advantage over the specified indirect-attribute baseline. It does not establish a complete representation of an individual or generalization across arbitrary situations.

The next empirical questions concern how much of that correspondence can be attributed to particular teaching signals, how reliably it can be calibrated for an individual, and how it changes when the representation is exercised across additional judgment dimensions, contexts, and constraints.

# 12. Future Research

The present experiment provides an initial empirical basis for studying computational representation of individual judgment. The next stage is to improve how person-specific information is represented and calibrated, then examine whether the approach can extend beyond food preference into broader forms of judgment and simulation.

## 12.1 Structured Representation of Individual Disposition

The present implementation represents food disposition primarily through explicitly supplied preferences, constraints, and examples. A natural next step is to investigate whether these signals can be organized into more structured representations of preference boundaries, tradeoffs, tolerances, and other disposition dimensions.

Such a representation could distinguish between individual examples and the broader relationships they express. For instance, several food judgments may provide evidence about a preference for particular sensory properties, preparation styles, or degrees of novelty. The research question is whether these abstractions improve correspondence on subsequent judgments without replacing the individual's own information with generic assumptions.

Preliminary work with a more structured food ontology is underway, but its results are not included in the present analysis. A controlled comparison between example-based and structured representations would help determine whether additional abstraction improves generalization, reduces teaching burden, or introduces new forms of distortion.

## 12.2 Calibration and Adaptive Teaching

A representation intended to exercise an individual's judgment should be able to improve through continued interaction with that individual. Future work can examine how alignment changes as additional information is supplied, which corrections are most informative, and when further teaching produces diminishing returns. Prospective experiments with versioned representations and held-out judgments would allow static and adaptive conditions to be compared directly.

A related objective is **individual calibration**: estimating how closely a Rep currently corresponds with the person it represents. Calibration could use periodic judgments or targeted probes to identify areas of uncertainty and guide additional teaching. The aim is to assess and improve the representation's correspondence with that individual.

## 12.3 Toward a Broader Representation of Individual Disposition

The present experiment examines food preference, but the broader research question concerns what information is needed to represent an individual's judgment across different domains. Within a domain, the first task is to identify which information is most useful for preserving correspondence with that individual's judgments. In food, the present approach uses dietary constraints, likes and dislikes, novelty preferences, and explicit corrections. Other domains may require different information, or may reveal useful relationships among dimensions already represented elsewhere.

A further question is how representations developed across domains can be combined. Future research can examine which domains contribute the most useful information about an individual, how much additional information each domain provides, and whether a smaller combination can support judgment across a broader range of situations. The objective is to investigate how a representation can become more broadly informative without requiring every possible preference or situation to be taught independently.

This leads to a larger representational question: what information must be retained for an individual to remain meaningfully distinguishable as that individual across a broad range of computationally exercised judgments? The aim is not to establish a universal minimum profile or a complete model of a person, but to investigate how individual distinctiveness can be represented and evaluated through a sufficiently informative combination of domains.

## 12.4 From Representation to Simulation and Persistence

A natural extension is to place such representations within simulated environments, where context and constraints can be varied and the representation exercised to generate judgments about the alternatives encountered there. In other words, simulation provides a way to explore how a person might judge or choose within an artificial scenario defined by a particular context and set of constraints.

Such experiments could range from everyday scenarios to organizational, operational, or civic settings. Their purpose would be to examine how a Rep behaves under changing circumstances, rather than to claim exact prediction of human behavior. The central question remains whether the resulting judgments maintain meaningful correspondence with the individual being represented.

Over a longer horizon, this raises the possibility of **persistent computational representation**: a representation that can be taught, corrected, calibrated, and reused across situations while retaining continuity with the individual. Persistence introduces further questions about updating, provenance, consent, and the boundaries of representation, but these need not be resolved by the present experiment.

As computational environments become increasingly populated by autonomous agents, a longer-term possibility is that a persistent representation could operate alongside autonomous AI agents as a computational representation of the individual it is intended to represent. In such environments, the Rep could provide a means for the individual's intentionally supplied judgment information to remain computationally present in interactions that would otherwise be conducted entirely by autonomous systems. This is a research direction rather than a capability established by the present experiment, but it gives the work a broader purpose.

The broader research direction is therefore to move from **representing a measurable component of judgment**, to **improving and calibrating that representation**, to **exercising it across increasingly varied situations**. Simulation is one early laboratory for that larger question.

# 13. Conclusion

This study examined whether intentionally supplied preference information could support a computational representation of individual judgment. In a bounded food domain, the resulting representations exhibited measurable correspondence with the judgments of the individuals they represented. They also generated aligned judgments for items absent from their final explicit profiles and outperformed a specified indirect-attribute baseline across multiple measures.

The findings support a substantive proposition: intentionally supplied information can support a computational representation that exhibits measurable correspondence with an individual's subsequent judgments within a specific domain. The experiment provides an initial empirical basis for this proposition, while leaving open how broadly the approach can be extended and which forms of information are most useful in other domains.

The comparative results also suggest that explicit teaching may be particularly informative for negative judgments. In the present experiment, the Rep-proxy difference was concentrated disproportionately in participant ratings of one or two stars, where the specified indirect-attribute baseline showed substantially weaker correspondence. This observation motivates further investigation of how boundaries, aversions, and other intentionally supplied information contribute to individual correspondence.

The results also identify opportunities for improving representation and evaluation. Alignment varied across participants, and the Rep used the five-point rating scale differently from participants, particularly at two stars. These observations motivate work on individual calibration, rating-scale fidelity, and more structured representations of disposition. They may constrain stronger claims about the present implementation, but they do not negate the observed correspondence.

The longer-term objective is not merely to generate plausible human responses without being bound to any particular individual, but to investigate how a computational representation can remain connected to the judgment of the person it represents.

This leads to a harder question:

> *What information about an individual must be represented for computational judgments to remain meaningfully connected to that individual's own judgments—and, in stronger future tests, distinguishable from those of other individuals or generic users?*

The present experiment provides an initial answer within food preference: intentionally supplied information can support measurable correspondence between a participant-specific computational representation and that participant's subsequent judgments. The quality of that correspondence can be evaluated and, in an adaptive setting, the representation can be progressively updated through additional teaching. Over a longer horizon, future work can test whether such representations can persist across domains and operate alongside autonomous AI agents while retaining demonstrable correspondence with the individuals they represent.

# Acknowledgments

The author thanks Alexander Gilgur for thoughtful review, detailed feedback, and valuable discussions that significantly improved the clarity and rigor of this work.

# Data Availability

Raw data, aggregated results and anonymized evaluation data are available from the author upon reasonable request.